\documentclass[final,3p]{elsarticle}

\usepackage[T1,T2A]{fontenc}
\usepackage[utf8]{inputenc}
\usepackage{amssymb}
\usepackage{amsmath}
\usepackage{xcolor}
\usepackage{graphicx}

\journal{Chaos, Solitons and Fractals}

\begin{document}

\begin{frontmatter}

\title{Inhomogeneity-induced stabilization of two-cluster chimera states \\ in the Kuramoto--Battogtokh model}

\author[inst1]{Maxim~I.~Bolotov\corref{cor1}}
\ead{maksim.bolotov@itmm.unn.ru}
\cortext[cor1]{Corresponding author}

\affiliation[inst1]{organization={Department of Control Theory, Lobachevsky State University of Nizhny Novgorod},
            addressline={Gagarin~Ave.~23}, 
            city={\\Nizhny Novgorod},
            postcode={603022}, 
            country={Russia}}

\author[inst1]{Vyacheslav~O.~Munyaev}
\author[inst1]{Grigory~V.~Osipov}
\author[inst1]{Lev~A.~Smirnov}

\begin{abstract}
The Kuramoto--Battogtokh model describes an ensemble of nonlocally coupled phase oscillators on a ring and serves as a paradigmatic model for the study of chimera states. In the classical case of equidistant oscillator placement or a uniform density distribution, only one-cluster chimeras are stable, whereas two-cluster states are unstable. It is natural to expect that spatial inhomogeneity, which breaks the strict symmetry of the system, would play a destructive role, further suppressing multicluster coherence. In this work we show that this is not the case: a bimodal distribution of static oscillator coordinates on a ring does not destroy but stabilizes two-cluster chimera states---both in-phase and anti-phase---with bistability arising in the region where their branches coexist. Based on the generalized Ott--Antonsen equations that take into account the spatial density profile, we develop methods for finding and analyzing the stability of stationary mean-field solutions and study the instability scenarios that lead to a change of attractors---a transition to a breathing regime or a change of the phase type of the chimera. We also show that near the stability boundary finite-size fluctuations of the spatial structure can destroy the chimera regime, while stochastic dynamics of the coordinates can lead to the spontaneous formation of two-cluster chimeras from a completely homogeneous synchronous state. The obtained results demonstrate that controlled spatial inhomogeneity can not only stabilize complex spatiotemporal structures but also open up new scenarios of collective dynamics in ensembles of coupled oscillators.
\end{abstract}


\end{frontmatter}

\section{Introduction}
\label{sec:Introduction}

The study of synchronization in large ensembles of coupled nonlinear oscillators remains one of the central problems of modern nonlinear dynamics~\cite{Kuramoto1984,Pikovsky2001,Acebron2005}. Over the past two decades, particular attention has been attracted by chimera states---spatiotemporal patterns in which regions of coherent (synchronous) and incoherent (asynchronous) behavior spontaneously coexist in a fully symmetric system of identical elements~\cite{Panaggio2015,Omelchenko2018}. Discovered in the pioneering work of Kuramoto and Battogtokh~\cite{Kuramoto2002} for a ring of nonlocally coupled phase oscillators with an exponential kernel, chimeras were quickly recognized as a universal phenomenon observed, in particular, in chemical~\cite{Tinsley2012}, mechanical~\cite{Martens2013}, and neuronal~\cite{Majhi2019} systems.

Decisive progress in the theoretical understanding of chimera states was achieved through the Ott--Antonsen reduction~\cite{Ott2008,Ott2009}. In the thermodynamic limit, as the number of oscillators tends to infinity, this approach makes it possible to replace the kinetic description in terms of the phase distribution density with a finite-dimensional dynamics on an invariant manifold~\cite{Omelchenko2018,Bick2020}. For spatially distributed systems, the local complex order parameter obeys the Ott--Antonsen integro-differential equation~\cite{Laing2009}, while the nonlocal interaction between oscillators is described by an auxiliary mean field which, in the simplest case of instantaneous diffusion, is related to the order parameter by a linear Helmholtz-type operator~\cite{Smirnov2017}. As a result, the problem reduces to a closed system of partial differential equations, which opens up broad possibilities for analyzing spatially inhomogeneous structures by methods of bifurcation theory~\cite{Omelchenko2013,Smirnov2017,Smirnov2018}.

In the mesoscopic description, a stationary chimera is a uniformly rotating solution with constant frequency in which the modulus of the local order parameter equals unity in the regions of full synchronization and is strictly less than unity in the regions of partial synchronization~\cite{Wolfrum2011,Smirnov2017}. Finding such profiles reduces to solving a boundary-value problem for a third-order system of ordinary differential equations, and their subsequent stability is determined by the point spectrum of the linearized operator, which exists against the background of a characteristic continuous spectrum~\cite{Xie2014,Smirnov2017,Smirnov2018}. This approach made it possible not only to describe rigorously the classical one-cluster chimeras but also to reveal a whole family of more complex states: multicluster~\cite{Maistrenko2014}, breathing~\cite{Bolotov2018,Omelchenko2022}, localized chimera solitons~\cite{Smirnov2022_soliton}, as well as turbulent chimeras~\cite{Bordyugov2010}.

Recently, Cestnik and Pikovsky~\cite{Cestnik2022_PRL,Cestnik2022_Chaos} proposed a hierarchy of exact finite-dimensional reductions for populations of phase oscillators, which contains the Ott--Antonsen manifold as the simplest, but not the only, invariant set. In these works it was shown that the dynamics of an ensemble subject to independent Cauchy noise or possessing a Lorentzian distribution of natural frequencies can be described by only six real differential equations. At the same time, arbitrary initial conditions generate trajectories that are asymptotically attracted to the Ott--Antonsen manifold, but on finite times exhibit substantially richer behavior. In the particular case of identical oscillators without noise, the reduction becomes the three real Watanabe--Strogatz equations~\cite{Watanabe1994}, and the constants of motion are expressed in terms of the initial phase distribution. Thus, the Cestnik--Pikovsky formalism provides a universal tool for analyzing both asymptotic regimes and transient processes that go beyond the classical Ott--Antonsen ansatz.

For a long time, inhomogeneity in ensembles of coupled oscillators was viewed predominantly as a destabilizing factor suppressing coherent regimes and narrowing the regions of their existence. In recent years, however, the opposite tendency has become increasingly clear---the constructive role of inhomogeneity. In particular, it was shown in Ref.~\cite{Bolotov2025} that frequency heterogeneity can stabilize cyclops and cluster states in Kuramoto networks with higher-harmonic coupling, even though these states are unstable in the fully identical system. As demonstrated in Ref.~\cite{Montanari2026}, a similar effect has a more general nature: inhomogeneity of nodal parameters and of the coupling structure can enhance the stability of collective states in a broad class of network systems, and disorder-promoted stability turns out to be typical for systems with non-Hermitian Jacobian matrices, which include, in particular, models with two-dimensional or higher-dimensional local dynamics. This phenomenon is based on symmetry breaking, which allows the system to reach parameter regions inaccessible in the fully symmetric case---an effect known as converse symmetry breaking. These results indicate that inhomogeneity should be regarded not only as a hindrance but also as a resource for controlling collective dynamics. It is therefore natural to ask what role spatial inhomogeneity---inhomogeneity of the arrangement of elements---plays in the stability of complex spatiotemporal structures such as chimera states.

At the same time, even within the standard Ott--Antonsen reduction, a fundamental question remains open: how does spatial inhomogeneity affect the existence, stability, and bifurcations of chimera states themselves, which are attractors and therefore must lie on (or near) this manifold? Despite the extensive literature, all the results listed above were obtained for the idealized situation of a strictly uniform (equidistant) distribution of oscillators in space. In real systems, however, inhomogeneities of various origins are inevitably present: static spatial inhomogeneity~\cite{Smirnov2021}, mobility of the elements~\cite{Wang2019}, additive noise~\cite{Cestnik2022_Chaos}, or inhomogeneous phase shift~\cite{Choe2017,Smirnov2024}.

The present work is devoted to a systematic study of the influence of static spatial inhomogeneity on chimera states in the classical Kuramoto--Battogtokh model. The inhomogeneity is introduced through the density of the oscillator coordinate distribution on the ring. In the limit of an infinite number of oscillators, we derive modified macroscopic Ott--Antonsen equations in which the density profile explicitly enters the Helmholtz equation for the mean field. The key result is the demonstration that a bimodal density distribution is capable of stabilizing two-cluster chimera states---both in-phase and anti-phase---which are unstable in the homogeneous case. We develop a numerical shooting method for constructing the corresponding stationary profiles and adapt the grid-shift variation technique for the reliable determination of their point spectrum~\cite{Smirnov2018}. The discovered bifurcation transitions between chimeras, as well as the scenarios of the emergence of nonstationary breathing states, substantially enrich the picture of collective dynamics in disordered oscillator ensembles.

The paper is organized as follows. In Sec.~\ref{sec:model}, the microscopic model of an ensemble of phase oscillators with an inhomogeneous density is presented and the transition to the macroscopic description in terms of the mean field is carried out. Section~\ref{sec:OA} is devoted to the derivation of the Ott--Antonsen equations for an inhomogeneous medium, the formulation of the shooting method for finding stationary chimera profiles, and the presentation of the algorithm for analyzing the linear stability of the found states, based on the separation of the continuous and point spectra. The results of the numerical study---existence diagrams, profiles, spectra, and scenarios of bifurcation transitions between different types of chimeras---are presented in Sec.~\ref{sec:dyn}. In Sec.~\ref{sec:random}, the influence of fluctuations of the spatial structure on the regimes predicted in the thermodynamic limit is considered, including in the presence of noise. Finally, in Sec.~\ref{sec:Conclusion}, the main conclusions and possible directions for further research are discussed.

\section{Model description}
\label{sec:model}

\subsection{Ensemble of nonlocally coupled phase oscillators}

We consider an ensemble of \(N\) identical nonlocally coupled phase oscillators placed on a one-dimensional ring of length \(L=1\). Each oscillator is characterized by a phase \(\varphi_n(t)\) and a fixed coordinate \(x_n \in [0,1)\), \(n = 1,\dots,N\). The spatial structure of the ensemble is not assumed to be uniform: the coordinates \(x_n\) are quantities distributed on the interval \([0,1)\) with a given probability density \(g(x)\). The evolution of the phases is governed by the system of equations
\begin{equation}\label{eq:phases}
	\dot{\varphi}_n = \omega + \frac{1}{N}\sum_{\tilde{n}=1}^{N} G(x_{\tilde{n}} - x_n)\, \sin(\varphi_{\tilde{n}} - \varphi_n - \alpha),
\end{equation}
which is the Kuramoto--Battogtokh model~\cite{Kuramoto2002} generalized to the case of an inhomogeneous spatial distribution of oscillators. Here \(\omega\) is the natural frequency (identical for all oscillators), \(\alpha\) is the phase shift parameter, and the coupling function \(G(x)\) describes the spatial nonlocality of the interaction.

In the thermodynamic limit \(N\to\infty\), the discrete sum in \eqref{eq:phases} turns into an integral over the spatial density of oscillators \(g(x)\):
\begin{equation}
	\frac{\partial \varphi}{\partial t} = \omega + \int_0^1 G(x-\tilde{x})\,g(\tilde{x})\sin\bigl(\varphi(\tilde{x},t)-\varphi(x,t)-\alpha\bigr)\,d\tilde{x}.
\end{equation}
The mean field acting on the elements of the ensemble is then defined as
\begin{equation}\label{eq:Hdef}
	H(x,t) = \int_0^1 G(x-\tilde{x})\,g(\tilde{x})\,e^{i\varphi(\tilde{x},t)}\,d\tilde{x}.
\end{equation}

In contrast to the classical Kuramoto--Battogtokh model~\cite{Kuramoto2002}, which employed an exponential kernel on an infinite line, here we use a wrapped kernel that accounts for the periodicity of the ring:
\begin{equation}\label{eq:Gkernel}
	G(x) = \frac{\kappa \cosh\bigl( \kappa |\{x\}-1/2| \bigr)}{2 \sinh(\kappa/2)},
\end{equation}
where the curly brackets denote the fractional part of a number: \(\{x\} = x - \lfloor x \rfloor\). The parameter \(\kappa>0\) sets the characteristic spatial scale of the nonlocal coupling (the coupling strength): for \(\kappa\gg1\) the interaction becomes almost local, whereas for \(\kappa\ll1\) the oscillators are coupled almost globally. The normalization of the kernel is chosen so that \(\int_0^1 G(x)\,dx = 1\), which preserves the gauge invariance of the model. In the limit of large length \(L\to\infty\), the function \(G(x)\) reduces to the exponential kernel \(G_{\text{KB}}(x)=\kappa e^{-\kappa|x|}/2\) used in the original work~\cite{Kuramoto2002}. The function \(G(x)\) is the Green's function of the one-dimensional Helmholtz equation~\cite{Smirnov2017,Smirnov2018}
\begin{equation}\label{eq:Helmholtz}
	\frac{\partial^2 H}{\partial x^2} - \kappa^2 H = -\kappa^2\,g(x)\,e^{i\varphi(x,t)}
\end{equation}
on the interval \([0,1)\) with periodic boundary conditions:
\begin{equation}
	H(0, t)=H(1, t),\quad \frac{\partial H}{\partial x}(0, t) = \frac{\partial H}{\partial x}(1, t).
\end{equation}
The appearance of the density \(g(x)\) on the right-hand side of \eqref{eq:Helmholtz} is a direct consequence of the very definition of the mean field \eqref{eq:Hdef}: in an inhomogeneous medium, the contribution of each infinitesimal interval \(\mathrm{d}\tilde{x}\) to the integral defining \(H\) is proportional not only to the value \(e^{i\phi(\tilde{x},t)}\) but also to the number of oscillators in this interval, which is given by the density \(g(\tilde{x})\). Therefore, after applying the Helmholtz operator to \eqref{eq:Hdef}, the source on the right-hand side becomes the product of the local order parameter (to be defined below) and the local oscillator density \(g(x)\).

\subsection{Spatial inhomogeneity}
\label{sec:heter}
We specify the spatial inhomogeneity of the ensemble by a bimodal wrapped Gaussian distribution
\begin{equation}\label{eq:gdist}
	g(x) = \frac{1}{2\sigma\sqrt{2\pi}}\sum_{k=-\infty}^{\infty}\Bigg( \exp\!\left[-\frac{(x-m_1-k)^2}{2\sigma^2}\right] + \exp\!\left[-\frac{(x-m_2-k)^2}{2\sigma^2}\right]\Bigg),
\end{equation}
where \(m_1\) and \(m_2\) are the centers of the two modes, \(\sigma\) is their common width, and the summation over integers \(k\) ensures the periodic continuation on the ring. This construction guarantees that \(g(x)\) is a well-defined density on the interval \([0,1)\) and satisfies the normalization condition \(\int_0^1 g(x)\,dx = 1\). For \(\sigma \ll |m_1-m_2|\), two well-separated regions of enhanced oscillator concentration form near the points with coordinates \(m_1\) and \(m_2\). In the opposite limit \(\sigma \gg 1\), the modes overlap completely and the distribution \(g(x)\) becomes practically uniform: \(g(x) \approx 1\). Thus, by varying the parameters \(m_1\), \(m_2\), and \(\sigma\), one can continuously pass from a strongly inhomogeneous to an almost uniform spatial density profile.
In the particular case of a uniform distribution \(g(x)\equiv1\), the formulated model reduces to the classical version of the Kuramoto--Battogtokh model on a ring, studied in detail in Refs.~\cite{Smirnov2017,Smirnov2018}. The presence of the density inhomogeneity \(g(x)\) leads to substantially richer dynamics and, as will be shown below, stabilizes multicluster chimera states.

The prescribed density \(g(x)\) describes the ensemble in the thermodynamic limit \(N\to\infty\). In numerical modeling, however, we always deal with a finite number of oscillators, and the question arises of how to construct, from the continuous distribution \eqref{eq:gdist}, a discrete set of coordinates \(x_1,\dots,x_N\) that would reproduce this distribution in the best possible way and would not introduce spurious fluctuations into the effective coupling field. Direct random sampling from \(g(x)\) formally solves the problem, but for finite \(N\) it leads to uncontrolled deviations of the local oscillator concentration from the prescribed density. Since in a system with nonlocal coupling it is the local density that determines the effective coupling strength between elements, such fluctuations can substantially distort the observed regimes and make the results poorly reproducible. We therefore use a deterministic placement procedure based on the inversion of the cumulative distribution function, which provides a uniform (in the sense of quantiles) filling of the interval \([0,1)\) in accordance with the prescribed density and preserves the symmetries of the problem at the discrete level (stratified sampling with equiprobable strata).

In the numerical experiments, the coordinates \(x_n\) are determined from the distribution \eqref{eq:gdist} by the inverse distribution function method. We introduce the cumulative distribution function
\[F(x) = \int_0^x g(\tilde{x})\,d\tilde{x}.
\]
Since the density \(g(x)\) is everywhere positive on \([0,1]\), the function \(F(x)\) is continuous and strictly monotonically increasing, mapping \([0,1]\) onto itself. Consequently, a unique inverse function \(F^{-1}\) exists, which ensures the correctness of the method.

Numerically, the function \(F(x)\) is constructed on a uniform grid \(x_j = j{\Delta x_K}\), \(j=0,\dots,K\), with a sufficiently small step \({\Delta x_K} = 1/K\). In our simulations we choose \(K=10001\). For each grid node the value of the density \(g_j = g(x_j)\) is computed from formula \eqref{eq:gdist}. Since the analytical normalization of \(g(x)\) may, generally speaking, be inaccurate due to the finite number of retained terms in the periodic series, a numerical normalization is performed: first, the integral
\[
I = \sum_{j=1}^{K} \frac{g_{j-1}+g_j}{2}\,{\Delta x_K}
\]
is computed by the trapezoidal rule, and then all values \(g_j\) are divided by \(I\), so that the integral becomes numerically equal to unity. Next, the array of values of the cumulative function is constructed by the trapezoidal rule:
\[
F_0 = 0, \qquad F_j = F_{j-1} + \frac{g_{j-1}+g_j}{2}\,{\Delta x_K}, \quad j=1,\dots,K.
\]
To eliminate possible round-off errors, the resulting array is normalized to the value \(F_K\), so as to guarantee \(F_K = 1\).

After that, an equidistant sequence of quantiles is specified:
\[
u_n = \frac{n-1/2}{N}, \qquad n=1,\dots,N.
\]
For each \(u_n\), the interval \([F_{j-1}, F_j]\) containing this quantile is found among the values \(F_j\), and the coordinate \(x_n\) is determined by linear interpolation:
\[
x_n = x_{j-1} + \frac{u_n - F_{j-1}}{F_j - F_{j-1}}\,{\Delta x_K}.
\]

The described algorithm yields a deterministic sequence of coordinates strictly ordered in ascending order. This generation method contains no random elements and, for a sufficiently large \(N\), accurately reproduces the prescribed density \(g(x)\). In addition, the choice of symmetric quantiles \(u_n\) with respect to the midpoint of the segment guarantees that, for a symmetric density, the shifts \({\varepsilon}_n = x_n - u_n\) satisfy the antisymmetry condition \({\varepsilon}_{N+1-n} = -{\varepsilon}_n\), thus preserving the symmetry of the problem at the level of the discrete ensemble.

The use of a deterministic arrangement is especially important when modeling the dynamics of ensembles with nonlocal coupling, since the density fluctuations inherent in purely random sampling can introduce perturbations into the effective interaction field and lead to poorly reproducible results. The proposed method makes it possible to avoid these artifacts and provides cleaner conditions for studying the influence of a prescribed inhomogeneity on the formation and stability of chimera states.

\section{Ott--Antonsen equations. Stationary chimera states}
\label{sec:OA}

\subsection{Mesoscopic description. Ott--Antonsen reduction}
\label{sec:mes}
To pass to the mesoscopic description, we introduce the local (coarse-grained) complex order parameter
\begin{equation}
	Z(x,t) = \frac{1}{2{\varrho}}\int_{x-{\varrho}}^{x+{\varrho}} e^{i\varphi(\tilde{x},t)} d\tilde{x},
\end{equation}
where the averaging is performed over a small \({\varrho}\)-neighborhood of the point \(x\). In the thermodynamic limit and under the Ott--Antonsen ansatz~\cite{Ott2008}, the dynamics of \(Z(x,t)\) obeys the equation
\begin{equation}\label{eq:OA}
	\frac{\partial Z}{\partial t} = i\omega Z + \frac{1}{2}\bigl(e^{-i\alpha} H - e^{i\alpha} H^* Z^2\bigr),
\end{equation}
where the field \(H(x,t)\) is expressed through \(Z(x,t)\) and the density \(g(x)\) as
\begin{equation}\label{eq:Hmacro}
	H(x,t) = \int_0^1 G(x-\tilde{x})\,g(\tilde{x})\,Z(\tilde{x},t)\,d\tilde{x}.
\end{equation}
Averaging the microscopic Helmholtz equation \eqref{eq:Helmholtz} and replacing \(e^{i\varphi(x,t)}\) by \(Z(x,t)\), we obtain the macroscopic equation for \(H(x,t)\):
\begin{equation}\label{eq:HelmholtzMacro}
	\frac{\partial^2 H}{\partial x^2} - \kappa^2 H = -\kappa^2\,g(x)\,Z(x,t).
\end{equation}
The system \eqref{eq:OA}, \eqref{eq:HelmholtzMacro} is closed and serves as the basis for the analysis of stationary chimera states.

In terms of the local order parameter \(Z(x,t)\), a chimera state is a spatially inhomogeneous profile in which regions of full local synchronization (\(|Z(x,t)|=1\)) coexist with regions of partial synchronization (\(|Z(x,t)|<1\)). Chimeras rotating with constant frequency \(\omega+\Omega\) correspond to solutions of the form \(Z(x,t)=z(x)e^{i(\omega+\Omega) t}\), for which the modulus \(|z(x)|\) equals unity on part of the interval and is less than unity on its complement.

We consider solutions rotating with constant frequency \(\Omega\), setting \(\omega=0\) and introducing the ansatz
\begin{equation}\label{eq:rotating}
	Z(x,t) = z(x)\,e^{i\Omega t}, \qquad H(x,t) = h(x)\,e^{i\Omega t}.
\end{equation}
Substituting into \eqref{eq:OA} yields the algebraic relation
\begin{equation}\label{eq:algebraic}
	i\Omega z = \frac{1}{2}\bigl(e^{-i\alpha} h - e^{i\alpha} h^* z^2\bigr).
\end{equation}
Equation \eqref{eq:algebraic} is a quadratic equation for \(z\). Following~\cite{Smirnov2018}, we choose its physical branch ensuring the condition \(|z(x)|\le 1\). This branch can be written explicitly as
\begin{equation}\label{eq:z_h}
	z(x) = -\frac{\Omega + \sqrt{\Omega^2 - |h(x)|^2}}{h^*(x)\,\exp\bigl[i(\alpha - \pi/2)\bigr]}.
\end{equation}
Expression \eqref{eq:z_h} is valid both in the regions of full synchronization (\(|h|\ge |\Omega|\), where \(|z|=1\)) and in the regions of partial synchronization (\(|h|<|\Omega|\), where \(|z|<1\)).

Substituting \eqref{eq:z_h} and the stationary ansatz \eqref{eq:rotating} into the Helmholtz equation \eqref{eq:HelmholtzMacro}, we obtain a closed second-order ordinary differential equation for the complex function \(h(x)\):
\begin{equation}\label{eq:hODE}
	h''(x) - \kappa^2 h(x) = -\kappa^2\, g(x)\,
	\frac{\Omega + \sqrt{\Omega^2 - |h(x)|^2}}{h^*(x)\,\exp\bigl[i(\alpha - \pi/2)\bigr]}.
\end{equation}
In contrast to the homogeneous case, Eq.~\eqref{eq:hODE} contains an explicit dependence on the coordinate through the oscillator density \(g(x)\). The periodicity of the ring imposes the boundary conditions
\begin{equation}\label{eq:hBC}
	h(0) = h(1), \qquad h'(0) = h'(1).
\end{equation}

Stationary states correspond to periodic solutions \(h(x)\) of Eq.~\eqref{eq:hODE} with boundary conditions \eqref{eq:hBC}. To construct them, we use the shooting method. We take into account that for a symmetric choice of the parameters of the distribution \(g(x)\), for example, when one of the modes is placed at \(x=0\) (\(m_1=0\)) and the other at \(x=1/2\) (\(m_2=1/2\)), the density \(g(x)\) becomes an even function with respect to \(x=0\) (taking periodicity into account). It is then natural to expect the existence of solutions possessing mirror symmetry with respect to the point \(x=0\) (or, equivalently, \(x=1/2\)). For such solutions, the initial conditions at \(x=0\) automatically take the form
\begin{equation}\label{eq:IC}
	h(0) = h_0, \qquad h'(0) = 0.
\end{equation}
The sought parameters of the problem are now the initial field amplitude \(h_0 > 0\) and the coupling scale \(\kappa\), while the rotation frequency \(\Omega\) can be considered fixed.

Integrating \eqref{eq:hODE} from \(x=0\) to \(x=1\) with the initial conditions \eqref{eq:IC}, we obtain the values \(h(1)\) and \(h'(1)\). The conditions for closing the periodic trajectory reduce to two real equalities
\begin{equation}\label{eq:shooting_cond}
	h(1) - h_0 = 0, \qquad h'(1) = 0.
\end{equation}
The left-hand sides of these equalities are nonlinear functions of the two unknowns \((h_0, \kappa)\) at fixed \(\Omega\):
\[
{\Phi}_1(h_0,\kappa) = h(1; h_0,\kappa)-h_0,\qquad
{\Phi}_2(h_0,\kappa) = h'(1; h_0,\kappa).
\]
Thus, the problem reduces to finding the root of the system \({\Phi}_1(h_0,\kappa) = 0\), \({\Phi}_2(h_0,\kappa) = 0\).

To single out chimera states among all possible solutions, one must choose the initial guess for the numerical method in a special way. A chimera profile is characterized by the modulus \(|h(x)|\) crossing the level \(|\Omega|\): in synchronous regions \(|h(x)| \ge |\Omega|\), while in partially synchronous regions \(|h(x)| < |\Omega|\). Therefore, as the starting value for the iterations one should take \(h_0\) close to \(|\Omega|\); with such a choice, the sought profile will with high probability possess regions both above and below the threshold \(|\Omega|\), which is exactly what corresponds to a chimera regime. The parameter \(\kappa\) can reasonably be estimated at the first step, for example, as a quantity of the order of the inverse width of the density peaks, \(\sigma^{-1}\).

The system \({\Phi}_1 = {\Phi}_2 = 0\) is solved numerically by Newton's method. At each iteration, one needs to compute not only the values \({\Phi}_1, {\Phi}_2\) but also their derivatives with respect to \(h_0\) and \(\kappa\). The derivatives can be estimated by finite differences, solving the linearized problem along the same trajectory. Converging from the indicated initial guess, the method yields the pair \((h_0, \kappa)\) satisfying the periodic boundary conditions. Varying \(\Omega\) thereafter, we trace the one-parameter families of chimera states in the parameter space \((\Omega, \kappa)\). The profiles \(h(x)\) obtained in this way and the coarse-grained order parameter \(z(x)\) reconstructed from formula \eqref{eq:z_h} describe stationary chimera structures. In the next subsection we analyze their stability.

\subsection{Linear stability of chimera states}
\label{sec:stab}

To analyze the temporal stability of the found stationary rotating chimera profiles \(z(x)\), \(h(x)\), we linearize the system \eqref{eq:OA}, \eqref{eq:HelmholtzMacro} near this solution. Setting
\[
Z(x,t) = \bigl(z(x) + \tilde{Z}(x,t)\bigr)e^{i\Omega t},\qquad
H(x,t) = \bigl(h(x) + \tilde{H}(x,t)\bigr)e^{i\Omega t},
\]
and retaining only terms linear in the perturbations \(\tilde{Z}\), \(\tilde{H}\), we obtain
\begin{equation}\label{eq:linearOA}
	\frac{\partial\tilde{Z}}{\partial t}
	= -\bigl[i\Omega + e^{i\alpha}z(x)h^*(x)\bigr]\tilde{Z}
	+ \frac{e^{-i\alpha}}{2}\tilde{H}
	- \frac{e^{i\alpha}}{2}z^2(x)\tilde{H}^*,
\end{equation}
where \(\tilde{H}\) is expressed through \(\tilde{Z}\) by the linear integral operator
\begin{equation}\label{eq:linearH}
	\tilde{H}(x,t) = \int_0^1 G(x-\tilde{x})\,\tilde{Z}(\tilde{x},t)\,g(\tilde{x})\,d\tilde{x}.
\end{equation}
Equation \eqref{eq:linearOA} together with \eqref{eq:linearH} constitutes an integro-differential problem for the complex field \(\tilde{Z}(x,t)\).

It is convenient to rewrite it in real form by decomposing \(\tilde{Z} = \zeta_1 + i\zeta_2\). The vector \(\boldsymbol{\zeta} = (\zeta_1,\zeta_2)^T\) then satisfies the operator equation
\begin{equation}\label{eq:operator}
	\frac{\partial \boldsymbol{\zeta}}{\partial t}
	= \bigl[\hat{\mathbf{M}} + \hat{\mathbf{K}}\bigr]\boldsymbol{\zeta},
\end{equation}
where \(\hat{\mathbf{M}}\) is the multiplicative operator
\begin{equation}\label{eq:M}
	\hat{\mathbf{M}} =
	\begin{pmatrix}
		\mu_1(x) & -\mu_2(x) \\
		\mu_2(x) & \phantom{-}\mu_1(x)
	\end{pmatrix},
\end{equation}
and the functions \(\mu_{1,2}(x)\) are expressed through the stationary profile \(h(x)\) as follows (cf.~\cite{Smirnov2018}):
\begin{equation}\label{eq:mu}
	\mu_1(x) =
	\begin{cases}
		-\sqrt{|h(x)|^2 - \Omega^2}, & |h(x)| \ge |\Omega|,\\[4pt]
		0, & |h(x)| < |\Omega|,
	\end{cases}
	\qquad
	\mu_2(x) =
	\begin{cases}
		0, & |h(x)| \ge |\Omega|,\\[4pt]
		-\sqrt{\Omega^2 - |h(x)|^2}, & |h(x)| < |\Omega|.
	\end{cases}
\end{equation}
The integral operator \(\hat{\mathbf{K}}\) is defined by the relation
\begin{equation}\label{eq:K}
	\hat{\mathbf{K}}\boldsymbol{\zeta} =
	\int_0^1 \hat{\mathbf{G}}(x,\tilde{x})\,\boldsymbol{\zeta}(\tilde{x})\,g(\tilde{x})\,d\tilde{x},
\end{equation}
where the \((2\times2)\)-matrix kernel \(\hat{\mathbf{G}}(x,\tilde{x})\) is constructed from the stationary profiles \(z(x)\), \(h(x)\) and the coupling kernel \(G(x-\tilde{x})\):
\begin{equation}\label{eq:Gmatrix}
	\hat{\mathbf{G}}(x,\tilde{x}) = \frac{1}{2}
	\begin{pmatrix}
		\cos\alpha - \eta_1(x) & \sin\alpha - \eta_2(x) \\[4pt]
		-\sin\alpha - \eta_2(x) & \cos\alpha + \eta_1(x)
	\end{pmatrix}
	G(x-\tilde{x}),
\end{equation}
and the auxiliary functions \(\eta_{1,2}(x)\) are expressed through the real and imaginary parts of \(z(x)\):
\[
\begin{aligned}
	\eta_1(x) &= \bigl(\mathrm{Re}\,z(x)\bigr)^2\cos\alpha - \bigl(\mathrm{Im}\,z(x)\bigr)^2\cos\alpha - 2\,\mathrm{Re}\,z(x)\,\mathrm{Im}\,z(x)\,\sin\alpha,\\
	\eta_2(x) &= \bigl(\mathrm{Re}\,z(x)\bigr)^2\sin\alpha - \bigl(\mathrm{Im}\,z(x)\bigr)^2\sin\alpha + 2\,\mathrm{Re}\,z(x)\,\mathrm{Im}\,z(x)\,\cos\alpha.
\end{aligned}
\]

The difference from the homogeneous case~\cite{Smirnov2017,Smirnov2018} consists solely in the fact that the integration in \eqref{eq:K} is carried out with the weight function \(g(\tilde{x})\), reflecting the inhomogeneous distribution of oscillators. Owing to this, the operator \(\hat{\mathbf{K}}\) remains compact if \(g(x)\) is piecewise smooth.

The spectrum of the operator \(\hat{\mathbf{M}}+\hat{\mathbf{K}}\) determines the stability of the chimera: instability arises in the presence of eigenvalues \(\lambda\) with \(\mathrm{Re}\,\lambda > 0\). The continuous spectrum \(\lambda_c\) is generated by the multiplicative operator \(\hat{\mathbf{M}}\) and represents a \(T\)-shaped set on the imaginary and negative real semi-axes, remaining neutrally stable or decaying. All information about possible instability is contained in the discrete (point) spectrum \(\lambda_p\).

To find \(\lambda_p\) numerically, we discretize problem \eqref{eq:operator} on a uniform grid \(x_j = x_0 + j{\Delta x_M}\), \(j=0,\dots,M-1\), \({\Delta x_M} = 1/M\), where the shift \(x_0 \in [0,{\Delta x_M})\) is a free parameter. The integrals are approximated by a quadrature formula (e.g., the midpoint rule), after which the problem reduces to computing the eigenvalues of a complex matrix of size \(2M \times 2M\). Following the method proposed in~\cite{Smirnov2017,Smirnov2018}, we vary \(x_0\) and track those eigenvalues that remain practically unchanged when the shift is varied; they are identified with the points of the point spectrum \(\lambda_p\). Eigenvalues that depend noticeably on \(x_0\) are attributed to approximations of the continuous spectrum and are excluded from consideration.

The described procedure makes it possible to reliably determine the stability boundaries of chimera states in an inhomogeneous medium. In the next section we present the results of its application to one-cluster and two-cluster chimeras arising for the bimodal distribution \eqref{eq:gdist}.

\section{Two-cluster in-phase and anti-phase chimeras induced by spatial inhomogeneity}
\label{sec:dyn}

\subsection{Numerical modeling and families of chimera regimes}
\label{sec:numeric}
To study the dynamics and stability of the found chimera states, we perform direct numerical simulations of the original system \eqref{eq:phases} with the kernel \eqref{eq:Gkernel} and the bimodal coordinate distribution \eqref{eq:gdist}. The initial conditions for the phases \(\varphi_n(0)\) are prepared as follows. First, the shooting method (Sec.~\ref{sec:mes}) is used to find the stationary profile of the mean field \(h(x)\) for fixed values of the frequency \(\Omega\), the coupling strength \(\kappa\), and the parameters of the distribution \(g(x)\). The corresponding complex local order parameter \(z(x)\) is computed from formula \eqref{eq:z_h}. Then, at each point \(x_n\) of the oscillator position, the local phase distribution is specified by the conditional density corresponding to the Ott--Antonsen ansatz~\cite{Ott2008,Omelchenko2013}:
\begin{equation}
\begin{aligned}
	&P(\varphi \mid z(x_n)) =
	\begin{cases}
		\delta\bigl(\varphi-\arg(z(x_n))\bigr),&\text{if $|z(x_n)|=1$},\\\displaystyle
		\frac{1-|z(x_n)|^2}{2\pi \bigl(1-2|z(x_n)|\cos\bigl(\varphi-\arg(z(x_n))\bigr)+|z(x_n)|^2 \bigr)},&\text{if $|z(x_n)|<1$},
	\end{cases}
\end{aligned} 
\label{eq::denc_phi}
\end{equation}
and the initial phase \(\varphi_n(0)\) is drawn independently from this distribution. After that, the system \eqref{eq:phases} with \(N=4096\) oscillators is integrated by the fourth-order Runge--Kutta method; the spatial coordinates \(x_n\) are preliminarily fixed by the stratified sampling method with equiprobable strata described in Sec.~\ref{sec:heter}. This approach makes it possible to observe both stable stationary chimeras and transitions between them as the parameters are varied.

\begin{figure}[htbp]
	\centering
	\includegraphics[width=0.9\columnwidth]{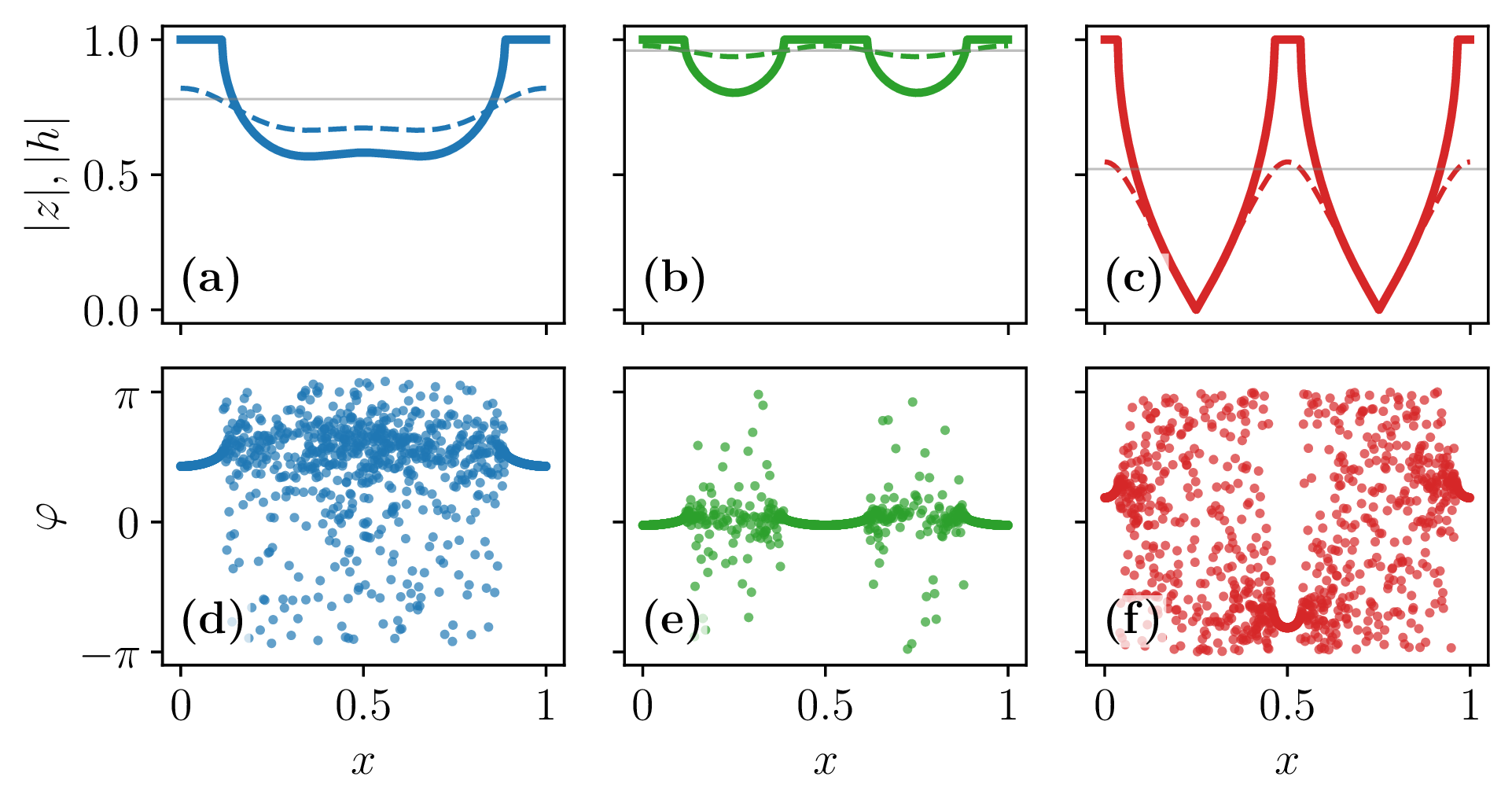}
	\caption{(a), (d) One-cluster chimera (blue color), (b), (e) two-cluster in-phase chimera (green color), (c), (f) two-cluster anti-phase chimera (red color). (a)--(c) Spatial profiles of the chimera states obtained by the method described in Sec.~\ref{sec:mes}. \(|z|\): solid lines, \(|h|\): dashed lines. (d)--(f) Dependences of the phases \(\varphi_n\) on the coordinates \(x_n\) satisfying the distribution \(g(x)\), for the corresponding spatial profiles of the fields \(|z(x)|\) and \(|h(x)|\) in panels (a)--(c). Parameters: \(N=1024\), \(\alpha=1.457\), \(m_1=0\), \(m_2=0.5\); (a), (d) \(\sigma=0.15\), \(\kappa=4.0423\), \(\Omega=-0.774\); (b), (e) \(\sigma=0.11\), \(\kappa=2.02\), \(\Omega=-0.959\); (c), (f) \(\sigma=0.15\), \(\kappa=7.358818\), \(\Omega=-0.521\).}
	\label{fig:fig0}
\end{figure}

We consider one-parameter families of chimera states differing in the number of synchronous clusters and the phase shift between them (Fig.~\ref{fig:fig0}). A one-cluster chimera possesses a single region of coherent elements surrounded by an asynchronous background (Fig.~\ref{fig:fig0}a,d). Two-cluster chimeras contain two spatially separated synchronous clusters. If the phases of the oscillators in these clusters are close, one speaks of an in-phase two-cluster chimera (Fig.~\ref{fig:fig0}b,e). When the clusters rotate in anti-phase, an anti-phase two-cluster chimera is realized (Fig.~\ref{fig:fig0}c,f). In the anti-phase case, the real and imaginary parts of the complex profiles \(z(x)\) and \(h(x)\) change sign twice on the interval \([0,1)\), while the moduli \(|z(x)|\) and \(|h(x)|\) reach deep minima (equal to zero) in the gap between the clusters, which indicates an almost complete asynchrony between them.

\begin{figure}[h!]
	\centering
	\includegraphics[width=0.55\columnwidth]{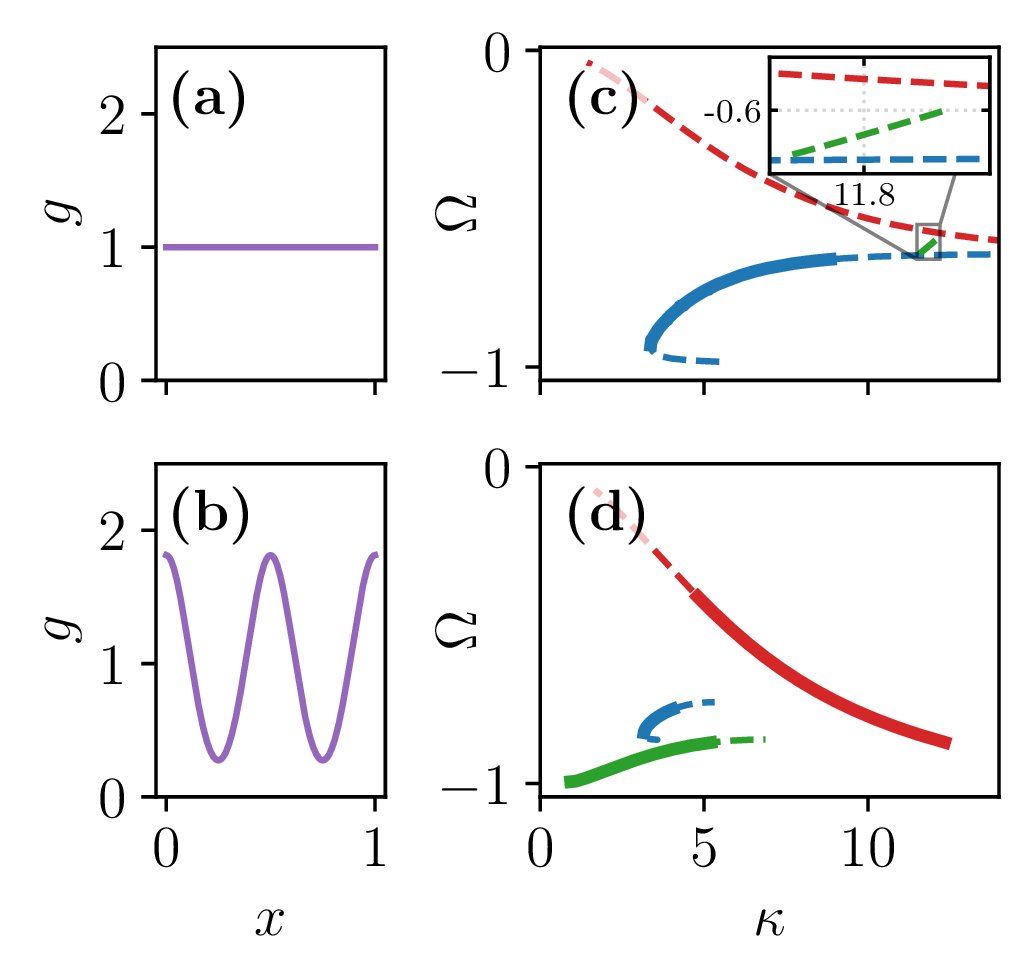}
	\caption{(a)--(b) The distribution density function \(g(x)\) \eqref{eq:gdist} for \(m_1=0\), \(m_2=0.5\) and different values of \(\sigma\): (a) \(\sigma=\infty\), uniform distribution \(g(x)\equiv1\); (b) \(\sigma=0.11\). (c)--(d) Coupling strength \(\kappa\) versus the frequency parameter \(\Omega\) for chimera states at \(\alpha=1.457\) and different values of \(\sigma\) corresponding to panels (a)--(b). Different markers correspond to the chimera types shown in Fig.~\ref{fig:fig0}. Stable chimeras are depicted by solid curves, unstable ones by dashed curves. Chimera solutions were found by the method described in Sec.~\ref{sec:mes}, and the stability analysis was performed by the method presented in Sec.~\ref{sec:stab}.}
	\label{fig:fig1}
\end{figure}

It was established earlier~\cite{Smirnov2017,Smirnov2018} that in the classical Kuramoto--Battogtokh model with exponentially decaying interaction tails and a uniform distribution of oscillator coordinates, only one-cluster chimeras are stable. Two-cluster states also exist in this case, but turn out to be linearly unstable and, as a consequence, are not observed in direct numerical simulations: the branch of in-phase two-cluster chimeras is extremely short, whereas the branch of anti-phase states extends over a significant range of parameters but remains unstable along its entire length (Fig.~\ref{fig:fig1}c).

The spatial inhomogeneity specified by the bimodal distribution \(g(x)\) with \(m_1=0\), \(m_2=0.5\) changes the picture drastically. Figure~\ref{fig:fig1} shows the curves \(\kappa(\Omega)\) for two values of the mode width: \(\sigma=\infty\), which corresponds to the uniform distribution \(g(x)\equiv1\) (Fig.~\ref{fig:fig1}a), and \(\sigma=0.11\), corresponding to a pronounced bimodal inhomogeneity (Fig.~\ref{fig:fig1}b). The branches of in-phase two-cluster chimeras are shown in green, and those of anti-phase chimeras in red. Solid segments of the curves correspond to stable states, dashed ones to unstable states. As \(\sigma\) decreases, the density peaks become narrower and more separated, which leads to a sharp expansion of the range of coupling strengths and frequencies in which two-cluster chimeras exist. Moreover, a significant part of these states acquires stability, which is reflected in the figure by solid segments of the corresponding branches.

In what follows, when describing the results, we restrict ourselves to the case \(\sigma = 0.11\), for which the effects of inhomogeneity are most pronounced (Fig.~\ref{fig:fig1}d). The structure of the stability regions here differs qualitatively from the homogeneous case. The branch of in-phase two-cluster chimeras becomes extended and stable starting from the smallest values of the coupling strength \(\kappa\) up to a certain threshold value \(\kappa_1\approx 5.2\). For \(\kappa > \kappa_1\) the in-phase chimera loses stability. The branch of anti-phase chimeras, in contrast, is stable starting from a certain threshold value \(\kappa_2 \approx 4.8\) and for all larger \(\kappa\), so that the red curve becomes solid. The key difference from the homogeneous case is that the stability regions of the two branches overlap: on the interval \(\kappa_2 < \kappa < \kappa_1\) both in-phase and anti-phase two-cluster chimeras are simultaneously stable. Bistability is realized in this region: depending on the initial conditions, the system settles either into an in-phase or into an anti-phase chimera regime.

\subsection{Two-cluster chimeras and the loss of their stability}
\label{sec:destruction}

Let us turn to a detailed description of the numerical results illustrating both stable two-cluster chimera regimes and the scenarios of their loss of stability. All calculations were performed for an ensemble of \(N=4096\) oscillators at \(\alpha=1.457\), \(m_1=0\), \(m_2=0.5\), \(\sigma=0.11\); the initial conditions were specified in accordance with the procedure described in Sec.~\ref{sec:numeric}. The stability of the stationary profiles was determined by analyzing the point spectrum of the linearized operator (Sec.~\ref{sec:stab}).

\textbf{Stable in-phase two-cluster chimera.} 
\begin{figure}[h]
	\centering
	\includegraphics[width=0.7\columnwidth]{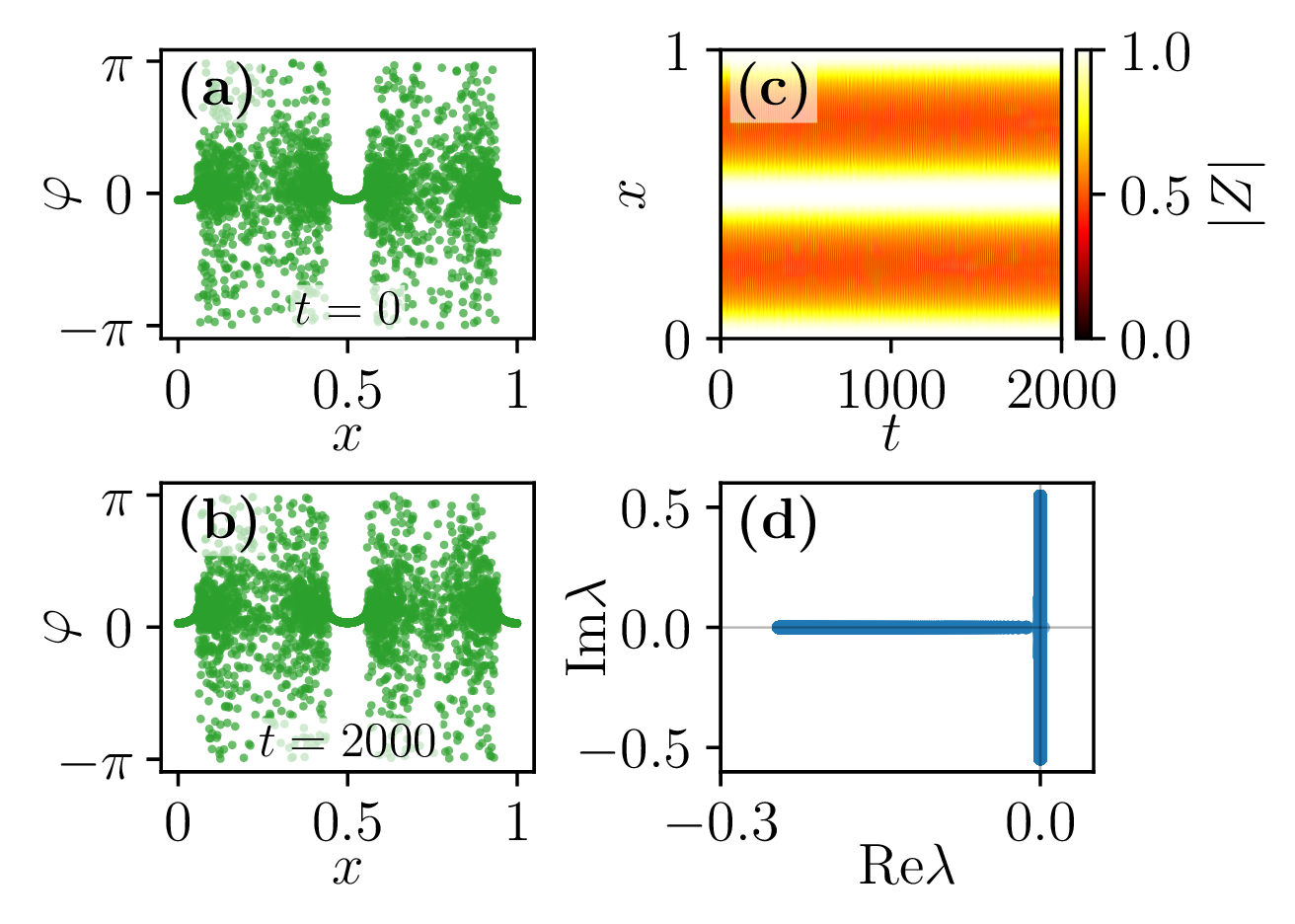}
	\caption{Stable two-cluster in-phase chimera. Panels (a)--(c) show the results of direct numerical simulations of Eqs.~\eqref{eq:phases}, \eqref{eq:Gkernel}, \eqref{eq:gdist} for \(N=4096\) oscillators. Panels (a) and (b): coordinates \(x_n\) and phases of the oscillators \(\varphi_n\) at the initial (\(t=0\)) and final (\(t=2000\)) time instants. Panel (c): spatiotemporal diagram \(|Z(x_n,t)|\). Panel (d) shows the spectrum of linear perturbations calculated by the method described in Sec.~\ref{sec:stab}. Parameters: \(\alpha=1.457\), \(m_1=0\), \(m_2=0.5\), \(\sigma=0.11\), \(\kappa=4.989\), \(\Omega=-0.874\).}
	\label{fig:fig2}
\end{figure}
\begin{figure}[h!]
	\centering
	\includegraphics[width=0.7\columnwidth]{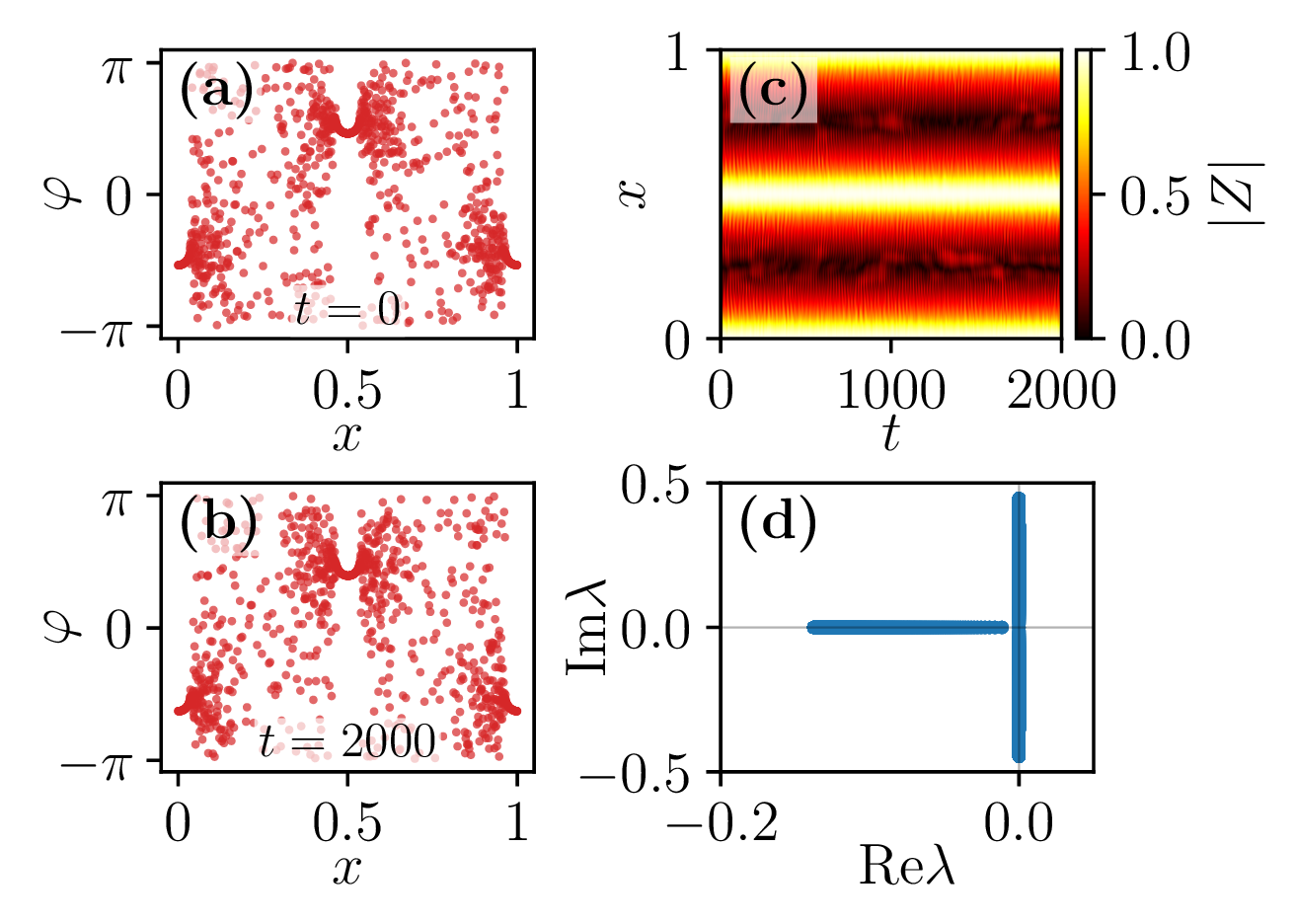}
	\caption{Stable two-cluster anti-phase chimera. Panels (a)--(d) show the same quantities as in Fig.~\ref{fig:fig2}. Parameters: \(\alpha=1.457\), \(m_1=0\), \(m_2=0.5\), \(\sigma=0.11\), \(\kappa=5.15\), \(\Omega=-0.446\).}
	\label{fig:fig3}
\end{figure}
Figure~\ref{fig:fig2} presents an example of a stable in-phase two-cluster chimera realized at \(\kappa=4.989\) (\(\Omega=-0.874\)). The spatial profile of the order parameter modulus \(|z(x)|\) (Fig.~\ref{fig:fig2}c) contains two symmetrically located regions of full synchronization separated by broad zones of partial synchronization. The phases of the oscillators in the two clusters are close (Fig.~\ref{fig:fig2}b), which determines the in-phase character of the state. The spectrum of linear perturbations (Fig.~\ref{fig:fig2}d) contains exclusively components of the continuous spectrum: all point eigenvalues are either absent or located in the left complex half-plane. This guarantees the linear stability of the profile. Direct numerical integration of the original system \eqref{eq:phases} confirms this conclusion: the spatiotemporal diagram \(|Z(x_n,t)|\) (Fig.~\ref{fig:fig2}c) demonstrates the persistence of the two-cluster structure up to times \(t=2000\) without any signs of drift or destruction.

\textbf{Stable anti-phase two-cluster chimera.}
As the coupling strength is increased to \(\kappa=5.15\) (\(\Omega=-0.446\)), a stable anti-phase two-cluster chimera is realized (Fig.~\ref{fig:fig3}). The spatial profile \(|z(x)|\) (Fig.~\ref{fig:fig3}c) still contains two synchronous regions; however, the complex profiles \(z(x)\) and \(h(x)\) change sign twice on the interval \([0,1)\). Accordingly, the phases of the oscillators in the two clusters differ by approximately \(\pi\) (Fig.~\ref{fig:fig3}b). In the gaps between the clusters, the order parameter modulus \(|z(x)|\) reaches deep minima close to zero, which indicates an almost complete local asynchrony. The spectrum of linear perturbations (Fig.~\ref{fig:fig3}d) also contains no unstable point modes, and direct numerical simulation confirms the stability of this regime (Fig.~\ref{fig:fig3}c). We note that the rotation frequency of anti-phase chimeras is noticeably smaller in modulus than that of in-phase chimeras at comparable values of \(\kappa\).

\begin{figure}[h]
	\centering
	\includegraphics[width=0.7\columnwidth]{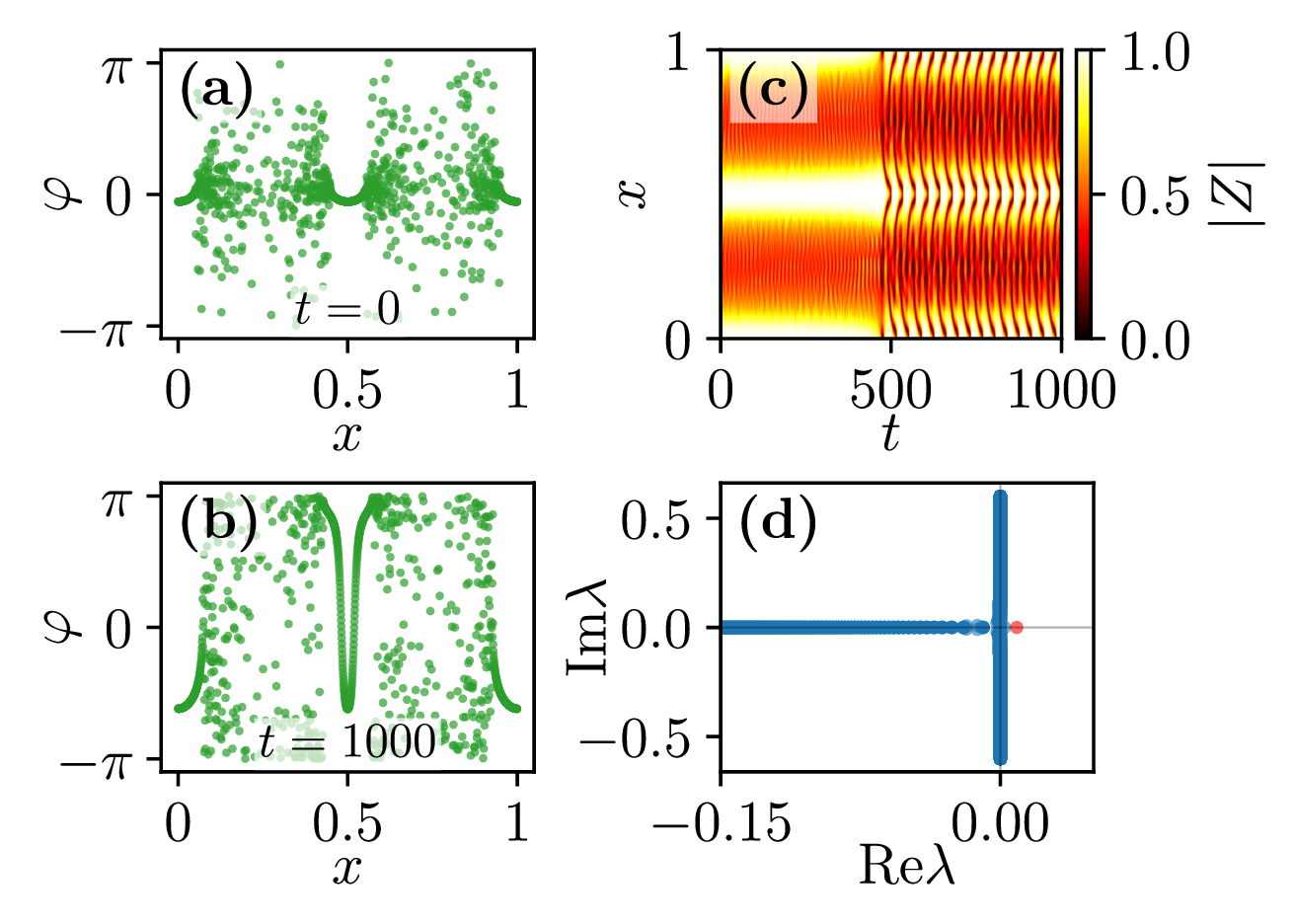}
	\caption{Unstable two-cluster in-phase chimera evolving to a breathing two-cluster chimera. Panels (a)--(d) show the same quantities as in Fig.~\ref{fig:fig2}. Parameters: \(\alpha=1.457\), \(m_1=0\), \(m_2=0.5\), \(\sigma=0.11\), \(\kappa=5.678\), \(\Omega=-0.866\).}
	\label{fig:fig4}
\end{figure}

\textbf{Unstable in-phase chimera and the emergence of a breathing regime.}
At \(\kappa=5.678\) (\(\Omega=-0.866\)) the in-phase two-cluster chimera loses stability. In its point spectrum, a single real eigenvalue \(\lambda_p > 0\) appears, crossing the imaginary axis (Fig.~\ref{fig:fig4}d). This corresponds to the development of monotonic instability: small perturbations grow exponentially without oscillations, and at the initial stage of the evolution we observe precisely this process---the gradual growth of perturbations in the vicinity of the original state (see Fig.~\ref{fig:fig4}c up to the time \(t \approx 500\)). As the growing perturbations drive the system out of the vicinity of the unstable chimera, it passes to a qualitatively different stable regime---a breathing two-cluster chimera, which exists at the same parameters and coexists with the original unstable structure. It is essential that the new regime arises not as a result of the transformation of the structure that has lost stability, but as a result of the system reaching another stable attractor; the instability itself plays the role of a mechanism that drives the system out of the vicinity of the original state. In the breathing regime, the local order parameter \(|Z(x_n,t)|\) undergoes periodic oscillations, and the sizes of the synchronous clusters vary periodically in time (Fig.~\ref{fig:fig4}c). The spatiotemporal diagram clearly reveals regular oscillations of the boundaries of the synchronous regions, whereas their spatial position remains fixed. Thus, the monotonic instability of the stationary in-phase chimera leads to a transition to a nonstationary but stable breathing regime, rather than to the birth of a qualitatively new state from the decaying structure. The two-cluster structure is preserved in this process.

\begin{figure}[h]
	\centering
	\includegraphics[width=0.7\columnwidth]{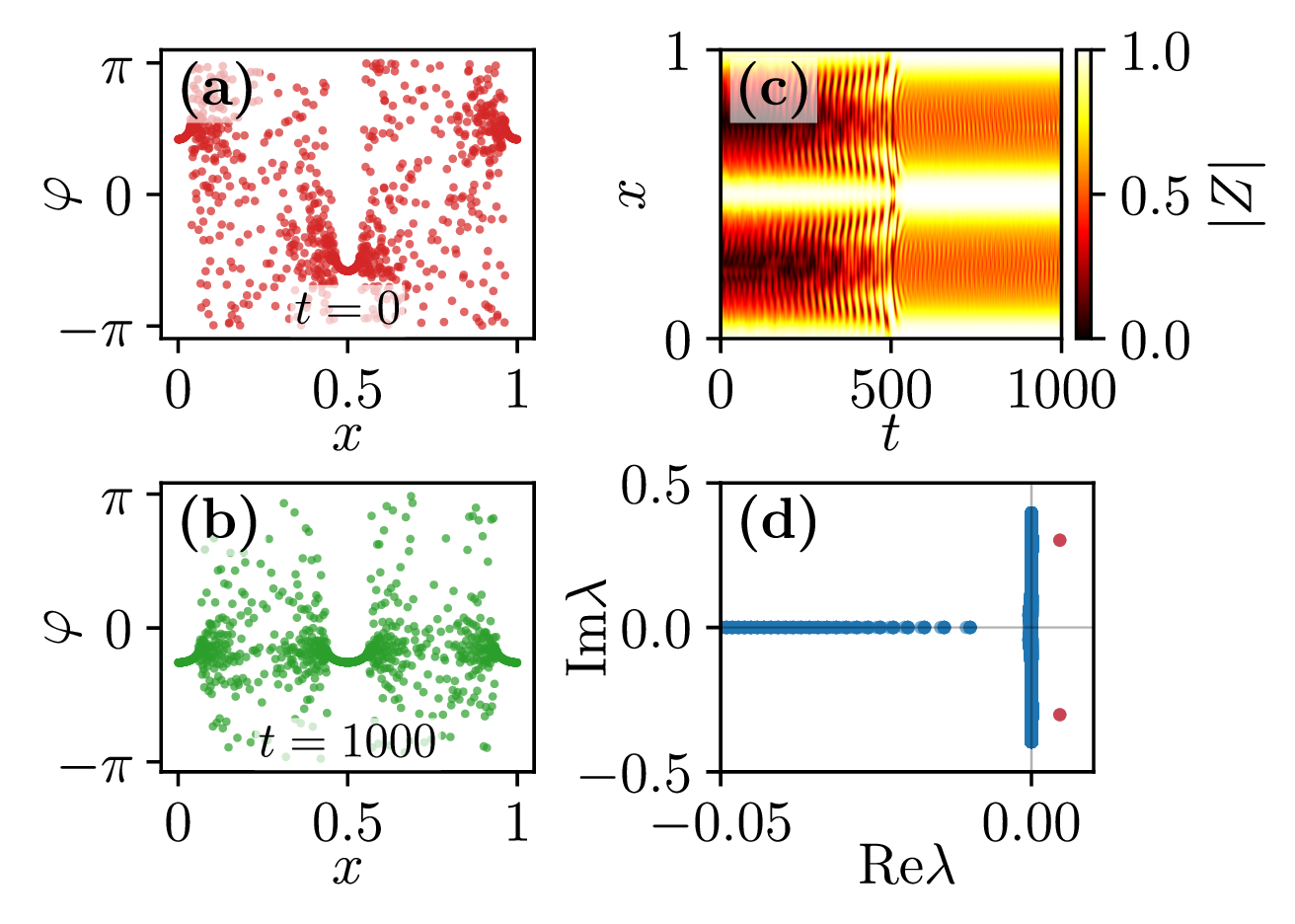}
	\caption{Unstable two-cluster anti-phase chimera evolving to a stable in-phase two-cluster chimera. Panels (a)--(d) show the same quantities as in Fig.~\ref{fig:fig2}. Parameters: \(\alpha=1.457\), \(m_1=0\), \(m_2=0.5\), \(\sigma=0.11\), \(\kappa=4.676\), \(\Omega=-0.396\).}
	\label{fig:fig5}
\end{figure}

\textbf{Unstable anti-phase chimera and transition to an in-phase chimera regime.}
Finally, at values of \(\kappa\) near the lower boundary of the stability region of anti-phase states (\(\kappa=4.676\), \(\Omega=-0.396\)), the anti-phase two-cluster chimera also becomes unstable, although the mechanism of loss of stability here is different. A pair of complex-conjugate eigenvalues with positive real part appears in the point spectrum (Fig.~\ref{fig:fig5}d), which corresponds to oscillatory instability. At the initial stage of the evolution we observe precisely the development of this instability---the oscillatory growth of perturbations in the vicinity of the original anti-phase state. As the growing perturbations drive the system out of the vicinity of the unstable structure, it passes to an in-phase two-cluster chimera that is stable at the same parameters. It is essential that here as well the new regime arises not as a result of the transformation of the structure that has lost stability, but as a result of the system reaching another stable attractor coexisting with the original one; the instability plays the role of a mechanism that drives the system out of the vicinity of the original state. Figures~\ref{fig:fig5}a,b show the initial (anti-phase) and final (in-phase) phase distributions: during the evolution the phases of the clusters approach each other, and the phase difference between them decreases from \(\pi\) to zero. The spatiotemporal diagram (Fig.~\ref{fig:fig5}c) demonstrates this transition as a rearrangement of the phase relations while the two-cluster spatial structure is preserved. Thus, the oscillatory instability of the anti-phase chimera leads to a change of the type of chimera attractor---a transition to an already existing in-phase regime---rather than to the birth of a new state from the decaying structure.

The performed study shows that spatial inhomogeneity not only stabilizes two-cluster chimeras but also leads to a rich picture of transitions between different types of chimera states. Depending on which particular type of eigenvalue crosses the imaginary axis---a real one or a complex-conjugate pair---different scenarios are realized: a transition to a breathing chimera or a change of the phase type of the two-cluster structure. In both cases, the loss of stability, apparently, is not accompanied by the birth of a qualitatively new regime directly from the decaying structure: the system passes to an attractor that already exists in the considered parameter region, and the instability plays the role of a mechanism that drives it out of the vicinity of the original state. It is essential that all the results described above were obtained for a deterministic arrangement of oscillators in the medium, specified by a fixed density \(g(x)\). This approach made it possible to single out the effects associated exclusively with the shape of the spatial density profile and to exclude artifacts caused by random fluctuations of the coordinates. Possible effects arising under a nondeterministic, including nonstationary, arrangement of oscillators will be the subject of a separate consideration in the next section.

\section{Dynamics under random oscillator placement and in the presence of noise}
\label{sec:random}

All the results presented in the previous sections were obtained within the mean-field description with a fixed density \(g(x)\). In numerical modeling, this description is implemented by generating the oscillator coordinates in accordance with the prescribed density, with each particular calculation corresponding to a specific spatial configuration of the ensemble. In real systems, however, the spatial arrangement of the elements is not strictly ordered, and a natural question arises of how robust the predicted regimes are with respect to the choice of this configuration and to fluctuations of the spatial structure. In the present section we investigate two independent sources of perturbations: static spatial inhomogeneity associated with a random realization of the coordinates, and dynamic noise acting on the oscillator phases.

\subsection{Static spatial inhomogeneity}
\label{sec:static_disorder}

To test the robustness of the found regimes against finite density fluctuations, we perform direct numerical simulations of the system \eqref{eq:phases} with the kernel \eqref{eq:Gkernel}, in which the oscillator coordinates \(x_n\) are generated as independent realizations of a random variable with density \(g(x)\) \eqref{eq:gdist} by the inverse distribution function method: \(x_n = F^{-1}(u_n)\), where \(u_n\) are independent random numbers uniformly distributed on \([0,1)\), and \(F(x) = \int_0^x g(\tilde{x})\,d\tilde{x}\) is the cumulative distribution function. Each realization yields its own spatial configuration of the ensemble with its inherent statistical spread of the local oscillator concentration. The analysis of several independent realizations makes it possible to assess to what extent the mean-field results persist under a realistic description of the spatial structure, where the position of each element is known only up to the distribution.

We fix the parameters exactly corresponding to the stable in-phase two-cluster chimera described in detail in Sec.~\ref{sec:destruction} and presented in Fig.~\ref{fig:fig2}: \(\alpha=1.457\), \(m_1=0\), \(m_2=0.5\), \(\sigma=0.11\), \(\kappa=4.989\), \(\Omega=-0.874\). The initial conditions are specified in the same way as before---through the conditional phase distribution corresponding to the found mean-field profile \(z(x)\). For each random realization of the coordinates \(\{x_n\}\), we integrate the system \eqref{eq:phases} with \(N=4096\) oscillators and monitor the evolution of the local order parameter.

\begin{figure}[htbp]
	\centering
	\includegraphics[width=1.0\columnwidth]{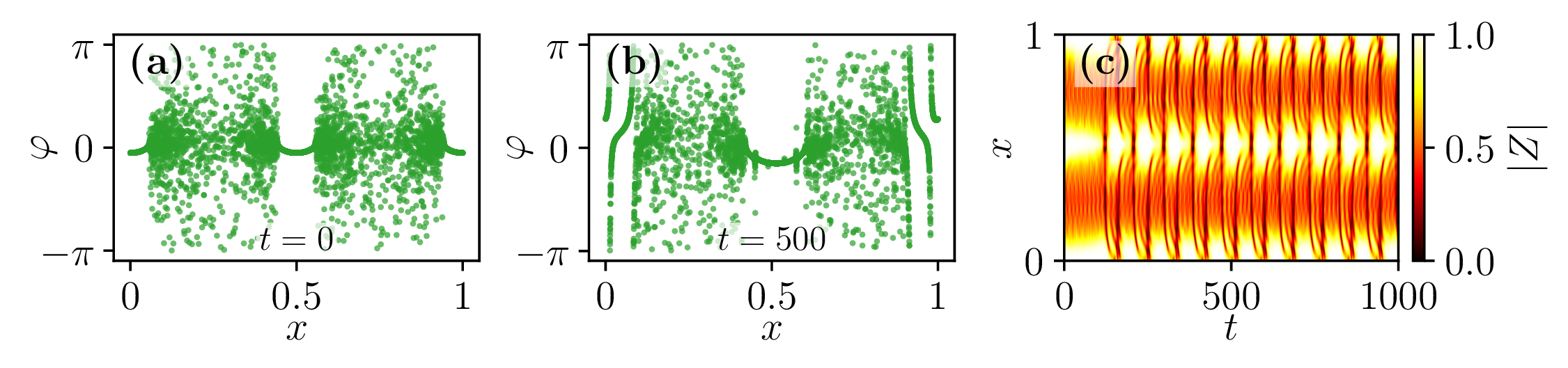}
	\caption{Destruction of a stable in-phase two-cluster chimera under the action of static spatial inhomogeneity. Panels (a) and (b): phase distributions of the oscillators at the initial (\(t=0\)) and some intermediate (\(t=500\)) time instants for one of the random realizations of the coordinates distributed according to \(g(x)\). Panel (c): spatiotemporal diagram \(|Z(x_n,t)|\) demonstrating the evolution of the original in-phase two-cluster regime to a breathing two-cluster chimera similar to that presented in Fig.~\ref{fig:fig4}. Parameters: \(\alpha=1.457\), \(m_1=0\), \(m_2=0.5\), \(\sigma=0.11\), \(\kappa=4.989\).}
	\label{fig:fig6}
\end{figure}

The analysis of several independent realizations shows that in many cases the system preserves the two-cluster in-phase chimera regime up to times \(t=2000\), which is consistent with the conclusions of the linear stability analysis and confirms the robustness of the found solution with respect to small density fluctuations. However, for some realizations of the static spatial inhomogeneity, one of which is presented in Fig.~\ref{fig:fig6}, the original in-phase two-cluster regime loses stability and evolves to a qualitatively different state---a breathing two-cluster chimera. This regime is similar in its characteristics to the breathing chimera to which the unstable stationary in-phase chimera led in Sec.~\ref{sec:destruction} (see Fig.~\ref{fig:fig4}): the local order parameter undergoes regular periodic oscillations, and the sizes of the synchronous clusters vary in time, whereas their spatial position remains fixed. The difference consists solely in the fact that in this case the transition is initiated not by the intrinsic point spectrum of the stationary solution, but by finite fluctuations of the spatial structure of the ensemble, which efficiently excite the same unstable mode.

It is essential that the observed destruction of the regime occurs in the parameter region located in the immediate vicinity of the stability boundary predicted by our theory in the thermodynamic limit. As was shown in Sec.~\ref{sec:destruction} on the basis of the eigenvalue spectra, at \(\kappa_1 \approx 5.2\) the in-phase chimera loses stability due to the appearance of a positive real eigenvalue in the point spectrum, and with a further increase in \(\kappa\) the system evolves precisely to the breathing regime. The value \(\kappa=4.989\) used in the present calculation lies below this threshold, and in the thermodynamic limit the corresponding profile is linearly stable. Nevertheless, the proximity to the stability boundary means that even relatively weak fluctuations introduced by the random arrangement of oscillators are capable of efficiently exciting a nearly neutral mode and leading to a restructuring of the attractor. This result demonstrates that mean-field predictions concerning the stability of chimera states should be interpreted with caution near the boundaries of the existence regions: near the stability threshold, finite-size fluctuations of the spatial structure can qualitatively change the observed dynamics, transferring the system to a nonstationary regime that in the thermodynamic limit is realized only at strictly larger values of the control parameter.

Thus, static spatial inhomogeneity does not destroy mean-field chimera structures as such, but can serve as a mechanism that transfers the system between different attractors near the boundaries of their stability. The obtained results are consistent with the general picture that fluctuations of the spatial structure play the role of an effective perturbation whose amplitude increases as the bifurcation threshold is approached.

\subsection{Dynamics in the presence of noise: formation of chimera regimes from a homogeneous state}
\label{sec:noise}

The previous sections were devoted to analyzing the stability of already formed chimera structures. It is natural, however, to pose the reverse question as well: can two-cluster chimeras arise spontaneously in a system that is initially in a completely homogeneous and synchronous state, and if so, what role does spatial inhomogeneity play in this process? In the present subsection we show that, in the presence of stochastic dynamics of the coordinates whose stationary distribution is specified by the density \(g(x)\), the system spontaneously evolves to the same bimodal spatial structure as in the deterministic case, while the oscillator phases form a stable two-cluster in-phase chimera regime. We thereby demonstrate that the chimera states considered above are not an artificial construction but arise as a natural attractor of an inhomogeneous stochastic system.

To quantitatively characterize the spatial distribution of the moving oscillators, we introduce the empirical density computed as a normalized histogram. We divide the interval \([0,1)\) into \({B}\) equal bins of width \({\Delta x_B} = 1/{B}\) with boundaries \(x_j = j{\Delta x_B}\), \(j=0,\dots,{B}\), and define
\begin{equation}\label{eq:gN}
	g_N(x,t) = \frac{N_j(x,t)}{N\,{\Delta x_B}},
	\qquad x\in[x_j,x_{j+1}),
\end{equation}
where
\[
N_j(x,t) = \sum_{n=1}^{N} \mathbf{1}\bigl\{x_n(t)\in[x_j,x_{j+1})\bigr\}
\]
is the number of oscillators whose coordinates at time \(t\) fall into the \(j\)-th bin. This quantity is a piecewise-constant approximation of the coordinate distribution density. In the thermodynamic limit \(N\to\infty\) and for a sufficiently small bin width \({\Delta x_B}\to0\), the empirical density tends to the prescribed density: \(g_N(x,t)\to g(x)\). It is the quantity \(g_N(x,t)\) that is used below to visualize the establishment of the bimodal spatial distribution; in constructing the spatiotemporal diagrams, \({B}=49\) bins were used.

The simulation was carried out in accordance with the following procedure. At the initial time \(t=0\), the oscillators were placed equidistantly on a ring of unit length, and their phases were set equal to zero: \(\varphi_n(0)=0\) for all \(n=1,\dots,N\). The system then evolved in accordance with the Langevin equations for the coordinates, supplemented by the equations for the phases \eqref{eq:phases}. The evolution of the coordinates was described by the stochastic differential equation
\begin{equation}\label{eq:langevin}
	\dot{x}_n(t) = -\frac{\partial U}{\partial x}\bigg|_{x=x_n} + \sqrt{2D}\,\xi_n(t),
\end{equation}
where \(\xi_n(t)\) is an independent white Gaussian noise of unit intensity, \(D\) is the diffusion coefficient, and the potential \(U(x)\) is chosen in the form
\begin{equation}\label{eq:potential}
	U(x) = -\ln g(x).
\end{equation}
Langevin equations for the coordinates of mobile oscillators have previously been applied to describe collective dynamics in a number of works. In Ref.~\cite{Peruani2010}, the Langevin equation for the coordinates of diffusing oscillators on a one-dimensional ring was used to show that the mobility of the elements induces global synchronization in periodic extended systems. In Refs.~\cite{Wang2019,Smirnov2021}, a similar stochastic description was applied to phase oscillators with nonlocal coupling, and the role of mobility turned out to be dual: in~\cite{Wang2019} the motion of the elements acted as an effective source of noise, destroying chimera states and accelerating global synchronization, whereas in~\cite{Smirnov2021} the spatial disorder introduced by the moving particles, on the contrary, promoted the stabilization of chimera structures. In the swarmalator model on a ring with thermal noise~\cite{Hong2023}, the stochastic equations are written for both coordinates and phases; it was shown that thermal noise in the absence of quenched disorder generates four collective states---disordered, phase wave, mixed, and synchronized---and qualitatively changes the structure of transitions between them. Finally, in~\cite{Li2022} nonlocally coupled oscillators randomly exchanged positions with their neighbors; it was established that mobility promotes synchronization for attractive coupling but destroys coherence for repulsive coupling, and that a meshlike structure of traveling waves arises at the border between coherent and incoherent regimes.

In all the works cited above, the motion of the elements was assumed to be either free (Brownian or ballistic) or reduced to a random exchange of positions, whereas in our formulation we introduce a drift term corresponding to the potential \eqref{eq:potential}. It is precisely this term that ensures the establishment of the prescribed coordinate distribution: the stationary solution of the corresponding Fokker--Planck equation turns out to be proportional to the density \(g(x)\), that is, at the macroscopic level it reproduces exactly the bimodal distribution that was used in deriving the mean-field equations. The drift term then takes the form
\begin{equation}
	-\frac{\partial U}{\partial x} = \frac{g'(x)}{g(x)},
\end{equation}
so that Eq.~\eqref{eq:langevin} can be rewritten as
\begin{equation}
	\dot{x}_n(t) = \frac{g'(x_n)}{g(x_n)} + \sqrt{2D}\,\xi_n(t).
\end{equation}
For the numerical integration, the Euler--Maruyama scheme was used: at each time step the coordinates were updated according to
\begin{equation}\label{eq:euler_maruyama}
	x_n(t+\Delta t) = x_n(t) + \frac{g'(x_n)}{g(x_n)}\,\Delta t + \sqrt{2D\,\Delta t}\;{w}_n,
\end{equation}
where \({w}_n \sim \mathcal{N}(0,1)\) are independent standard normal random variables. The periodicity of the ring was taken into account by reducing the values of \(x_n\) modulo unity after each step. The phase variables were integrated simultaneously with the coordinates using the same scheme as in the previous sections, with the coupling kernel \(G(x_{\tilde{n}}-x_n)\) recalculated instantaneously. The calculations used the values \(N=1024\), \(\alpha=1.457\), \(m_1=0\), \(m_2=0.5\), \(\sigma=0.11\), \(\kappa=2.81\), \(D=3\times10^{-3}\), and a time step \(\Delta t=10^{-3}\).

\begin{figure}[ht!]
	\centering
	\includegraphics[width=0.75\columnwidth]{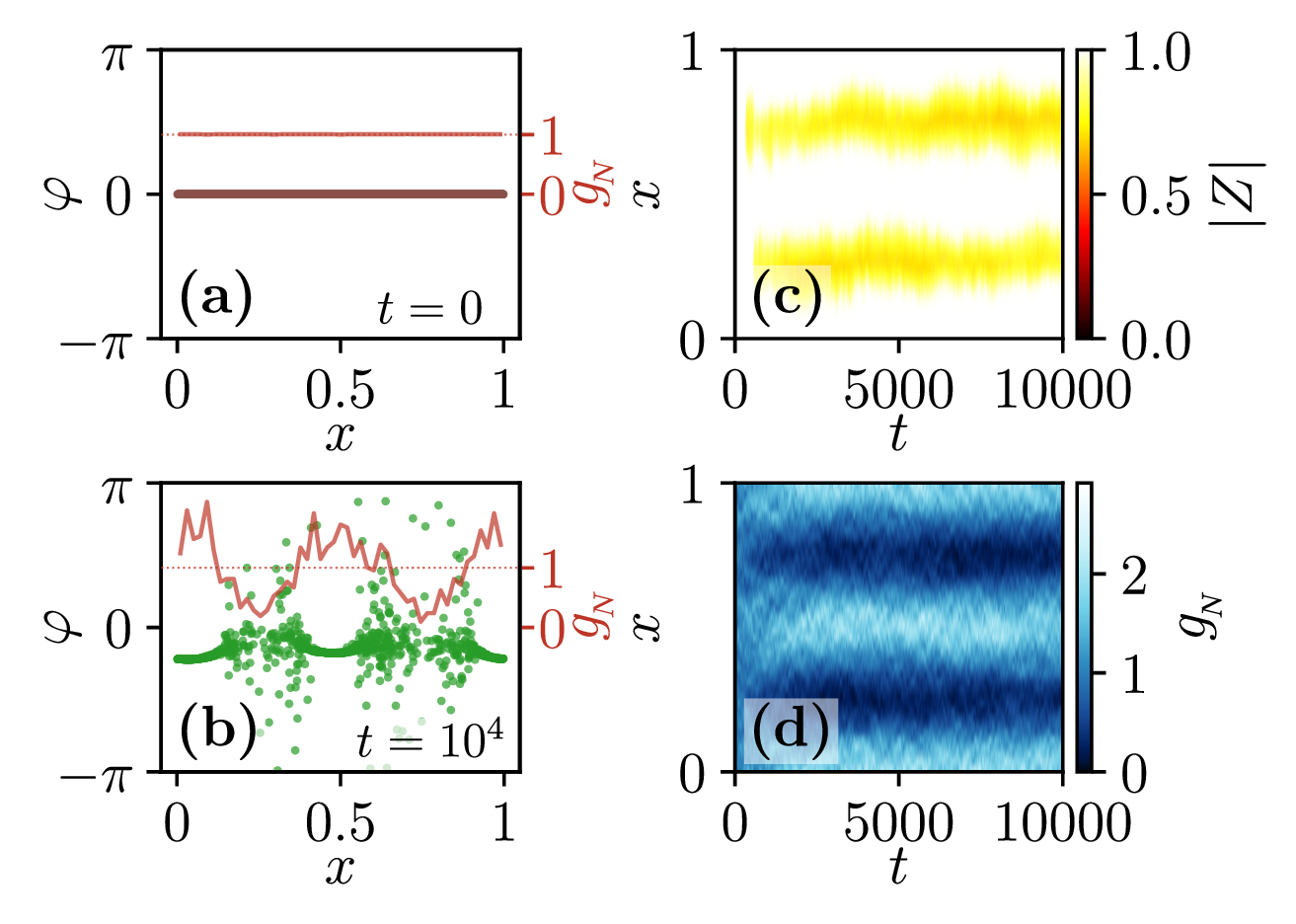}
	\caption{Spontaneous formation of a two-cluster in-phase chimera in a system with stochastic coordinate dynamics~\eqref{eq:langevin}. (a), (b): distributions of the oscillator phases \(\varphi(x_n,t)\) and of the empirical density of their coordinates \(g_N(x,t)\) \eqref{eq:gN} at the initial (\(t=0\)) and final (\(t=10^4\)) time instants, respectively. (c): spatiotemporal diagram of the local order parameter modulus \(|Z(x_n,t)|\), demonstrating the formation of a two-cluster in-phase regime. (d): spatiotemporal diagram of the empirical density \(g_N(x,t)\), illustrating the establishment of the bimodal distribution. Parameters: \(\alpha=1.457\), \(m_1=0\), \(m_2=0.5\), \(\sigma=0.11\), \(\kappa=2.81\), \(D=3\times10^{-3}\), \(\Delta t=10^{-3}\), \(N=1024\).}
	\label{fig:fig7}
\end{figure}

The simulation results are presented in Fig.~\ref{fig:fig7}. At the initial time, the phase distribution is trivial: all oscillators have zero phase, and their coordinates form a uniform lattice (Fig.~\ref{fig:fig7}a). As the system evolves, the drift term determined by the potential \eqref{eq:potential} gradually rearranges the spatial arrangement of the oscillators: the regions corresponding to the maxima of the density \(g(x)\) near the points \(m_1=0\) and \(m_2=0.5\) become preferable, and over time the coordinates form a stable bimodal distribution. This process is clearly visible in the spatiotemporal diagram of the empirical density \(g_N(x,t)\) (Fig.~\ref{fig:fig7}d), where the initial homogeneous band gradually splits into two distinct concentrations localized around the indicated values.

Simultaneously with the rearrangement of the spatial structure, the formation of the phase pattern also takes place. As can be seen in the spatiotemporal diagram of the local order parameter modulus \(|Z(x_n,t)|\) (Fig.~\ref{fig:fig7}c), a two-cluster in-phase chimera regime arises spontaneously in the system: in the vicinity of the density maxima, two regions of full synchronization form, separated by zones of partial synchronization. The phases of the oscillators in the two clusters turn out to be close, which confirms the in-phase character of the emerging state (Fig.~\ref{fig:fig7}b). This regime persists stably at large times and in its characteristics coincides with the in-phase two-cluster chimera found earlier from the analysis of stationary solutions \eqref{eq:hODE} and presented in Fig.~\ref{fig:fig2}.

It is essential that the spontaneous formation of the chimera occurs precisely due to the inhomogeneity of the spatial distribution: in the limit \(\sigma \to \infty\), that is, upon passing to a uniform density, the two-cluster structure does not arise. Thus, spatial inhomogeneity acts not only as a factor stabilizing already existing chimeras but also as a mechanism inducing their emergence from a trivial initial state in the presence of noise. This result complements the picture built in the previous sections and shows that the chimera regimes considered are natural attractors of inhomogeneous stochastic ensembles of phase oscillators.

\section{Conclusions}
\label{sec:Conclusion}

In the present work we have studied the influence of static spatial inhomogeneity on the existence, stability, and dynamics of two-cluster chimera states in an ensemble of nonlocally coupled phase oscillators. As a model of inhomogeneity, we used a bimodal wrapped Gaussian distribution of the oscillator coordinates on a ring, specified by the density \eqref{eq:gdist}, which forms two spatially separated regions of enhanced element concentration. It has been shown that such an inhomogeneity radically changes the picture of collective dynamics as compared with the classical Kuramoto--Battogtokh model with a uniform distribution of oscillators.

In the thermodynamic limit, a closed macroscopic system of Ott--Antonsen equations has been derived, in which the density profile enters both the integral definition of the mean field and the right-hand side of the Helmholtz equation for it. This made it possible to describe the homogeneous and inhomogeneous cases in a unified way and to carry out a consistent analysis of stationary rotating chimera profiles. A numerical method for finding such profiles has been developed, based on reducing the problem to a boundary-value problem for the complex mean-field function and solving it by the shooting method at a fixed rotation frequency. It has been shown that a special choice of the initial guess makes it possible to single out precisely the chimera solutions. In addition, a method for analyzing linear stability has been adapted, based on the discretization of the linearized operator with a free grid shift, which makes it possible to reliably separate the point spectrum from the continuous one.

The key result of the work consists in demonstrating that spatial inhomogeneity is capable not of destroying but of stabilizing two-cluster chimeras, which in the homogeneous case turn out to be linearly unstable and therefore unobservable. It has been shown that for sufficiently narrow density peaks, extended branches of stable in-phase and anti-phase two-cluster chimeras form in the parameter space. The stability regions of these branches overlap, which leads to bistability: depending on the initial conditions, either an in-phase or an anti-phase chimera regime is established in the system. This demonstrates that controlled spatial inhomogeneity acts as an efficient mechanism for controlling the type of the emerging chimera structure. All the results described above were obtained for a particular spatial configuration of the ensemble, whose coordinates were generated as independent realizations of a random variable with density \(g(x)\) by the inverse distribution function method.

The scenarios of the loss of stability of two-cluster states have been studied in detail. It has been shown that the character of the instability is determined by the type of eigenvalues crossing the imaginary axis. Under monotonic instability, associated with the appearance of a positive real eigenvalue, the in-phase chimera loses stability, and the system passes to a nonstationary breathing regime in which the sizes of the synchronous clusters vary periodically in time. Under oscillatory instability, associated with the appearance of a pair of complex-conjugate eigenvalues with positive real part, the anti-phase chimera also loses stability, and the system settles into a stable in-phase two-cluster regime. In both cases, the loss of stability, apparently, is not accompanied by the birth of a qualitatively new regime directly from the decaying structure: the system passes to an attractor that already exists in the considered parameter region. In other words, the observed transitions correspond rather to a change of attractors than to the bifurcational birth of new states.

The role of finite-size fluctuations of the spatial structure has been investigated separately. It has been shown that, upon passing from a single fixed spatial configuration to a statistical ensemble of random realizations of the coordinates distributed according to the same density, the stable mean-field regimes are preserved in most cases. However, near the stability boundary predicted by the theory in the thermodynamic limit, individual realizations of the static inhomogeneity lead to the destruction of the in-phase chimera and its evolution to a breathing regime similar to that realized at strictly larger values of the control parameter. This result shows that near bifurcation thresholds, mean-field predictions concerning stability should be interpreted with caution, and finite-size fluctuations can qualitatively change the observed dynamics.

Finally, it has been demonstrated that two-cluster chimeras can arise spontaneously from a completely homogeneous and synchronous initial state in a system with stochastic coordinate dynamics. The Langevin equation with a potential whose stationary distribution is proportional to the prescribed density has been solved numerically; to quantitatively characterize the spatial distribution of the moving oscillators, the empirical density \(g_N(x,t)\) was used. It has been shown that, as the bimodal spatial distribution is established, the oscillator phases form a stable in-phase two-cluster chimera regime coinciding with that found earlier from the analysis of stationary solutions. This result indicates that the chimera states considered are natural attractors of inhomogeneous stochastic ensembles, rather than an artificial construction arising only under specially selected initial conditions.

The obtained results open up a number of directions for further research. First, of interest is the analysis of the influence of discrete fluctuations arising from the use of a random distribution of the natural frequencies of the oscillators on the multistability of the observed dynamics. The preliminary results presented in this work show that even weak fluctuations of the spatial structure are capable of switching the system between coexisting attractors, and a systematic study of this effect for ensembles with a frequency spread will make it possible to refine the limits of applicability of the mean-field description. Second, the influence of external noise on the stability and bifurcations of two-cluster chimeras deserves detailed investigation. The brief results presented in the final section demonstrate that the stochastic dynamics of the coordinates not only does not destroy chimera regimes but also promotes their spontaneous formation from a homogeneous state; a further study of the role of noise intensity and its correlation properties will make it possible to reveal new scenarios of noise-induced transitions in disordered ensembles of coupled oscillators.
\section*{Declaration of competing interest}
The authors declare that they have no known competing financial interests or personal relationships that could have appeared to influence the work reported in this paper.

\section*{Data availability}
No data was used for the research described in the article.

\section*{Acknowledgments}
This work was supported by the Russian Science Foundation under projects No.~22-12-00348-P (existence and stability of chimeras, deterministic case, Secs.~\ref{sec:model}--\ref{sec:dyn}) and No.~23-12-00180-P (static inhomogeneity, moving particles, Sec.~\ref{sec:random}).


\end{document}